\documentclass[twocolumn,twocolappendix]{aastex701}

\usepackage{amsmath}
\usepackage{bm}
\usepackage{siunitx}
\usepackage{cleveref}
\crefname{equation}{Eq.}{Eqs.}
\Crefname{equation}{Eq.}{Eqs.}
\usepackage{caption}

\newcommand{\lcdm}{$\Lambda$CDM}
\defcitealias{Truong2026a}{JT26}
\newcommand{\T}{[\citetalias{Truong2026a}]}
\newcommand{\strat}[1]{\textsc{#1}} %

\begin{document}

\title{Alert-Driven Triggering in Multiplexed Spectroscopic Surveys for Type Ia Supernova Cosmology}

\newcommand{\berkeley}{\affiliation{Department of Physics, University of California, Berkeley, CA 94720, USA}}
\newcommand{\lbnl}{\affiliation{E.O. Lawrence Berkeley National Laboratory, 1 Cyclotron Rd., Berkeley, CA, 94720, USA}}

\author[orcid=0009-0004-8106-9452]{Jannik Truong}
\berkeley
\lbnl
\email[show]{jannik@berkeley.edu}

\author[]{Greg Aldering}
\lbnl
\email[]{galdering@lbl.gov}

\author[]{John Banovetz}
\lbnl
\email[]{jdbanovetz@lbl.gov}

\author[]{Saul Perlmutter}
\berkeley
\lbnl
\email[]{saul@lbl.gov}

\begin{abstract}

Type Ia supernovae (SNe~Ia) near the epoch of dark energy--matter equality are particularly sensitive probes of dynamical dark energy. Wide-field multi-object spectrographs such as DESI, 4MOST, and Subaru/PFS can obtain spectra of live supernovae at scale, thereby lowering the systematics floor of otherwise photometry-only campaigns. We develop strategies for transient programs that piggyback on such highly multiplexed parent spectroscopic surveys by re-prioritizing their observing queue based on candidates derived from transient alerts, which we call \emph{active triggering}. Ranking tiles by candidate count, and breaking ties in favor of tiles whose candidates become unobservable sooner, already comes within a few percent of the yield attainable with perfect foresight. If each pointing is observed two to three times per uniform data release of the parent survey, active triggering retains most of its potential yield without requiring additional pointings. Applied to the remainder of DESI~Run~1, these principles yield more than three times as many near-peak SN~Ia spectra as alert-agnostic passive scheduling, while accelerating survey completion. The resulting sample is straightforward to characterize. Spare fibers make loose and reproducible selection cuts affordable --- if a fraction $p$ of candidates are desired, active triggering achieves around $\sqrt{p}$ of the yield from a perfectly clean selection pool, compared to $p$ for single-object follow-up. With tiers of different depths, a luminosity-dependent selection is avoided if deeper tiers are blind to shallower ones and observing windows are fixed. In this way, the scheduler imposes minimal selection effects beyond those of the alert stream.

\end{abstract}


\section{Introduction}
\label{sec:introduction}

Type Ia supernovae provided the first direct evidence for the accelerating expansion of the Universe \citep{Riess1998,Perlmutter1999}. They remain a strong probe of cosmic distances, especially in the era of accelerated expansion ($z\lesssim0.6$), which is the redshift range expected to be key for testing \lcdm\ versus dynamical dark energy \citep[hereafter JT26]{Truong2026a}. Here they best complement measurements of Baryon Acoustic Oscillations \citep{DESIDR2BAO2025} and the Cosmic Microwave Background \citep{Planck2020}.

The Vera C. Rubin Observatory \citep{Ivezic2019LSST} will discover hundreds of thousands of SNe, and SN cosmology will quickly enter an era where systematics dominate analyses --- especially photometry-only ones in which SN type, redshift, and host association must all be inferred from imaging. With current inference techniques, each of these has been shown to bias the recovered dark energy parameters \citep{Vincenzi2023,Qu2024,Mitra2025} at a level that becomes more and more relevant as statistical power grows. Real-time spectroscopic follow-up is desirable because it addresses these systematics directly for traditional supernova cosmology analyses, in which standardized distances are inferred from the SN light curves. It confirms the SN type, and provides a live spectroscopic redshift that anchors the match to the correct host galaxy. 

Spectra near maximum light of sufficient quality can also be used to measure the distances to supernovae differentially by comparing them to their spectroscopic ``twins'' \citep{Fakhouri2015}. This concept has been generalized to employ any near-peak spectrum with the Twins Embedding framework \citep{Boone2021a,Boone2021b}, trained on $z\lesssim0.1$ SN~Ia spectrophotometry from the Nearby Supernova Factory \citep{Aldering2002SNFactory}. Twins Embedding has since been applied to $z<0.1$ spectra from the Zwicky Transient Facility \citep{Ganot2025} and to measure the distance to a SN~Ia at $z>2$ observed with the James Webb Space Telescope \citep{Greiveldinger2026}. The Nancy Grace Roman Space Telescope \citep{Rose2021b} and the Lazuli Space Observatory \citep{Roy2026Lazuli} are expected to obtain large numbers of high-redshift spectra. A wide-field spectroscopic program could fill the gap between these nearby and high-redshift samples, where sensitivity to dynamical dark energy is largest \T.

\subsection{The era of multi-object spectrographs}

Modern wide-field fiber-fed multi-object spectrographs (MOS) on 4--\SI{8}{m} class telescopes make live spectroscopic follow-up affordable at scale. Instruments such as Subaru/PFS \citep{Takada2014PFS}, DESI \citep{DESI2016}, 4MOST \citep{deJong20194MOST}, and WEAVE \citep{Jin2024WEAVE} capture thousands of spectra per exposure, with fields of view of order a square degree or more per pointing. A follow-up program for Rubin transients is planned for 4MOST, where its five-year Time-Domain Extragalactic Survey \citep[TiDES;][]{Frohmaier2025TiDES} will follow up live Rubin transients over a \SI{4.2}{deg^2} field of view in whichever fields 4MOST observes, without changing its pointings. For DESI, spare fiber transient programs for obtaining both live spectra \citep[DESI Transients Survey;][]{Hall2026} and host galaxy redshifts \citep[MOST hosts;][]{Soumagnac2024MOSTHosts} are already implemented, leveraging the telescope's large \SI{8}{deg^2} field of view. DESI and 4MOST both probe the redshift range $z<0.6$, where new SNe currently add the most constraining power on the dynamical dark energy parameters $w_0$ and $w_a$ \T.\footnote{\T\ quote $z_{\rm VL}^{\rm dark}=0.3$ for a single nominal DESI dark exposure. That is the limit for a \emph{volume-limited} sample --- one in which SNe~Ia a full magnitude fainter than average remain classifiable --- and not the limit for typing a supernova; average-brightness SNe~Ia are classifiable out to $z\approx0.45$.}

\begin{figure}
    \centering
    \includegraphics[width=\columnwidth]{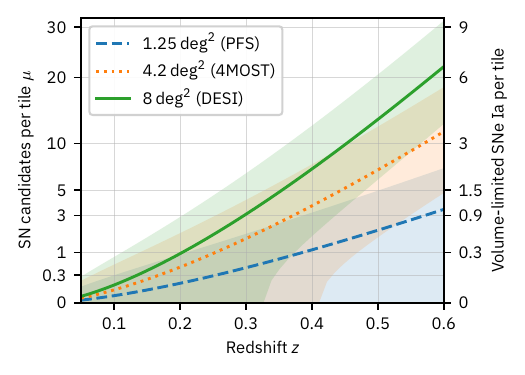}
    \caption{Expected number of live candidates, and volume-limited SNe~Ia near peak (defined throughout this paper as within $\pm\SI{5}{d}$ of maximum light) per pointing as a function of redshift, for fields of view of \SI{1.25}{deg^2} (PFS-like; \citealt{Tanaka2026PFSops}), \SI{4.2}{deg^2} (4MOST-like), and \SI{8}{deg^2} (DESI-like), assuming perfect detection and redshift completeness. We assume a probability of a candidate passing magnitude cuts belonging to the volume-limited sample of true SNe~Ia of $p_{\rm VL,Ia}=0.3$ (see \T\ and \S\ref{sec:p}). Shaded bands show $\mu\pm2\sqrt{\mu}$, which contain the candidate counts of roughly $95\%$ of all tiles. An \SI{8}{deg^2} DESI-like tile reaches a mean of one live SN~Ia only at $z\approx0.3$. These small counts, and the correspondingly large relative fluctuations, are what make it worthwhile to coordinate spectroscopic pointings with photometric discovery rather than schedule them independently.}
    \label{fig:sn_count}
\end{figure}

There are two ways to follow up transients with such instruments. In \emph{passive triggering}, the parent survey, i.e.\ the main program of the instrument, schedules its pointings without regard to live SN alerts, and spare fibers are assigned to live SNe that happen to fall in a planned tile. In \emph{active triggering}, candidates derived from these alerts also influence which tiles are observed next. The algorithm that chooses these tiles every night is called the \emph{scheduler}, and in this paper we explore different schedulers for active triggering. \T\ proposed active triggering for DESI, and compared it to passive triggering. They implemented a simplified scheduler to estimate SN counts, but left a practical prescription of how to execute such a survey for future work. This paper now aims to find generalizable strategies for active trigger follow-ups with multi-object spectrographs, and address remaining practical concerns: What is actually the optimal observing and scheduling strategy? How can we select tiles without introducing selection effects? And what constraints does piggybacking on a parent survey impose in practice?

\Cref{fig:sn_count} shows the expected number of SNe~Ia and candidates near maximum light in a single MOS pointing, as a function of redshift and for representative fields of view, assuming the rates from \citet{Rodney2014}, using their fit to all available data.\footnote{We assume a flat \lcdm\ cosmology with $H_0 = \SI{70}{km.s^{-1}.Mpc^{-1}}$ and $\Omega_m = 0.3$.} We define a supernova as \emph{live} within $\pm\SI{5}{d}$ of maximum light in the observer frame throughout this paper. This definition sets the candidate counts in \Cref{fig:sn_count}. For scheduling (\S\ref{sec:scheduling} onward), a candidate instead counts as live for a fixed window of ten days, starting at its trigger (\S\ref{sec:practical}). For a trigger about five days before maximum light, this covers the same $\pm\SI{5}{d}$. SN absorption features are most prominent near peak, so such a window comfortably allows spectroscopic typing, and it roughly coincides with the $\pm\SI{5}{d}$ rest-frame window in which Twins Embedding is applicable \citep{Boone2021a}. The counts for a randomly chosen tile are of order unity to ten across the accessible redshift range, which already makes multi-object spectrographs far more efficient than single-object follow-up campaigns. But those counts are still orders of magnitude below the thousands of fibers available. A dedicated supernova survey would therefore leave most of the focal plane unused, so the most economical mode for a wide-area supernova program is to piggyback on a survey whose primary targets already fill the majority of fibers, as both TiDES and DESI do.

These instruments differ in field of view, and therefore in the mean number of candidates per pointing~$\mu$. The other important survey parameter is the number of tiles~$M$ available on a given night, which depends on the tile size, the overlap of the footprint with the alert stream, and observability. The relative gain of active over passive triggering grows as $\mu$ decreases and as $M$ increases (\S\ref{sec:p}), while the number of SNe available to the scheduler scales roughly as $\mu M$.

\subsection{Opportunities and challenges for multi-object spectrographs}

For MOS surveys the constraint is therefore not fibers, but pointing selection and telescope time usage. A supernova only gets a useful spectrum taken if the telescope visits its field while it is bright. Rubin will discover far more transients than can be followed up with enough integration time --- especially for SNe~Ia at $z>0.1$ \T, where the exposure time needed for a usable spectrum grows steeply. Optimized observing strategies are thus imperative.

The per-tile live candidate counts versus redshift shown in \Cref{fig:sn_count} come with correspondingly large relative Poisson fluctuations. This variance presents an opportunity to observe more supernovae. For example, if there is one near-peak supernova candidate per tile on average, over a third of tiles will not contain any SNe, while the top $8\%$ contain three or more, and the top $2\%$ contain four or more. A survey that points where the supernovae happen to be, rather than observing a predetermined sequence of tiles, can harvest the upper tail of this distribution and increase its yield by a factor of a few at fixed telescope time.

A further advantage of multiplexing concerns selection effects. Targets are selected by applying cuts --- typically in magnitude, and possibly on early light-curve behavior --- to candidates identified in photometric surveys. This defines for each tile a candidate pool that is inevitably contaminated with non-Ia transients. For one-object-at-a-time follow-up, every non-Ia observed is a SN~Ia not observed, so the efficiency of obtaining SNe~Ia is exactly equal to the fraction of SNe~Ia, $p_\mathrm{Ia}$, in the ingested alert stream. Maximizing the yield would thus require aggressive pre-selection based on photometric classifiers. However, this risks imprinting the photometric classifier's own biases onto the cosmological sample. Single-object follow-up thus faces a direct trade-off between the sample size and control of selection effects.

A multi-object spectrograph is not bound by this trade-off in the same way. Once a tile is scheduled, additional objects can usually be assigned to fibers that otherwise would be unused or have low priority, at essentially no extra cost in observing time. Loose and easily characterized cuts therefore become affordable, leading to a representative sample of SNe~Ia, with purity achieved by spectroscopic classification. But tiles must still be \emph{ranked} by some priority using photometric information alone. When $p_\mathrm{Ia}$ is low, the tiles with the most candidates are not necessarily those with the most SNe~Ia, so contamination degrades the ranking itself.

We derive the observational efficiency as a function of the fraction~$p$ of candidates that are desired (e.g.\ $p = p_\mathrm{Ia}$ if all SNe~Ia are desired) in \S\ref{sec:p}, and show that a MOS can retain a large SN~Ia sample even with loose cuts. \S\ref{sec:scheduling} develops and compares active triggering strategies, \S\ref{sec:practical} discusses further prescriptions to keep the sample as unbiased as possible, and \S\ref{sec:integration} addresses the practical constraints of operating such a program piggybacking off a host survey. We summarize in \S\ref{sec:conclusions}.

\section{Probabilistic modeling of observational efficiency}
\label{sec:p}

\subsection{Setup}\label{sec:setup}

Consider a survey with $M$ tiles available to select from on a given night. Each tile~$i$ contains $N_i$ candidates that pass some set of initial selection cuts. The candidate counts are drawn independently from a Poisson distribution,\footnote{This neglects the clustering of transients across tiles. Large-scale structure (LSS) contributes less than a tenth of the tile-to-tile variance of the counts for the tile sizes and depths considered here \citep[][in prep.]{Truong2027Env}. Since LSS affects desired and non-desired objects similarly, it would moreover make the total count a slightly better proxy for the desired count, so the Poisson assumption made here is conservative.} where the mean~$\mu$ is the average number of live candidates\footnote{The time window in which a candidate is considered live may vary from survey to survey, depending on what the survey considers to be a time window within which the candidate is scientifically useful.} within each tile:
\begin{equation}\label{eq:poisson_N}
  P(N = n) = \frac{\mu^n \, e^{-\mu}}{n!}\,.
\end{equation}

Each candidate passing these selection cuts is independently a \emph{desired} object with probability~$p$, or a \emph{non-desired} object with probability~$1-p$. Whether an object is desired is subject to survey design; desired objects could for example be all SNe~Ia, or SNe~Ia within a volume cut. With only basic selection cuts applied, typical values are $p=0.7$ if the desired objects are all SNe~Ia, and $p=0.3$ if they are only the volume-limited SNe~Ia (see \T, \S4.2.1 for a brief review).

Let $k_i$ denote the number of desired objects (the signal) and $k'_i = N_i - k_i$ the number of non-desired supernovae (the noise) on tile~$i$. Signal and noise are independent.\footnote{By the Poisson thinning theorem, the independent labeling of each Poisson event yields $k_i \sim \mathrm{Poisson}(p\mu)$ and $k'_i \sim \mathrm{Poisson}((1-p)\mu)$ as independent Poisson variables. Note that while $k$ and $k'$ are independent, $k$ and $N = k + k'$ are not.}

We compare three ways to rank the tiles available on a single night, which we call \emph{rankers}. Ranking is only one component of a scheduler, which must also decide when to observe a tile (\S\ref{sec:scheduling}).
\begin{enumerate}
  \item The \emph{greedy ranker} ranks tiles by the total number of candidates passing selection cuts and observes the highest-ranked tiles. It sees and selects on $N_i = k_i + k'_i$, picking the tile~$i$ for which $N_i$ is largest. This represents a realistic active trigger that cannot distinguish desired from non-desired objects before observation.
  \item The \emph{oracle ranker} knows perfectly whether each candidate is desired and selects on the signal $k_i$ alone, picking the tile for which $k_i$ is largest. This is equivalent to a greedy ranker acting on a perfectly pure candidate list, and sets the ceiling on achievable performance.
  \item Lastly, the \emph{random ranker} ranks the $M$ available tiles in random order. With no selection advantage, it serves as the passive-trigger baseline (observations scheduled agnostic of transient alerts).
\end{enumerate}

Because $k$ and $N$ are correlated, a realistic greedy selection preserves some selection advantage. In this section, we quantify how much.

\subsection{Top-tile yield: Gaussian approximation}\label{sec:gaussian}

We now derive the efficiency advantage when selecting the single top-ranked tile. The exact yields involve sums over the Poisson maximum that have no closed form (\S\ref{sec:exact}). To build intuition, we first approximate the Poisson distributions by Gaussians. Although this approximation is poor at small~$\mu$, it captures the qualitative behavior and yields a closed-form result.

\subsubsection{Greedy ranker yield}

The total count $N \sim \mathrm{Poisson}(\mu)$ is approximated by a
Gaussian with mean and variance both equal to~$\mu$:
\begin{equation}
  N \approx \mu + \sqrt{\mu}\,Z\,, \qquad Z \sim \mathcal{N}(0,1)\,.
\end{equation}
The tile with the maximum total count contains
\begin{equation}\label{eq:N_greedy}
  E[N_{\rm greedy}] \approx \mu + \sqrt{\mu}\, a_M\,,
\end{equation}
where $a_M \approx \sqrt{2\ln M}$ is the leading-order approximation for the expected maximum of $M$ draws
from a standard normal distribution $\mathcal{N}(0,1)$ (e.g. \citealt{Majumdar2020}, Section III.B.2). Since a fraction~$p$ of the candidates on any
tile are desired on average, the signal on the selected tile is
\begin{equation}\label{eq:k_greedy_gaussian}
  E[k_{\rm greedy}] = p\, E[N_{\rm greedy}]
  \approx p\mu + p\sqrt{\mu}\, a_M\,.
\end{equation}

\subsubsection{Oracle ranker yield}

The signal count $k \sim \mathrm{Poisson}(p\mu)$, which the oracle knows
perfectly, is approximated by $k \approx p\mu + \sqrt{p\mu}\,Z$. Its top
pick is expected to contain
\begin{equation}\label{eq:k_oracle_gaussian}
  E[k_{\rm oracle}] \approx p\mu + \sqrt{p\mu}\, a_M
\end{equation}
desired objects.

\subsubsection{Random ranker yield}

The random ranker gains no selection advantage, so its expected
signal yield is simply
\begin{equation}\label{eq:k_rand}
  E[k_{\rm rand}] = p\mu\,.
\end{equation}

\subsubsection{The selection advantage}

The selection advantage describes how many more desired objects are selected over the random baseline. The oracle ranker's advantage is

\begin{equation}
  \Delta_{\rm oracle} = E[k_{\rm oracle}] - E[k_{\rm rand}] = \sqrt{p\mu}\,a_M\,,
\end{equation}
while the greedy ranker's selection advantage is
\begin{equation}
  \Delta_{\rm greedy} = E[k_{\rm greedy}] - E[k_{\rm rand}] = p\sqrt{\mu}\,a_M\,.
\end{equation}
The realistic greedy ranker thus retains the fraction
\begin{equation}\label{eq:frac_advantage}
  \boxed{\eta = \frac{\Delta_{\rm greedy}}{\Delta_{\rm oracle}}
 = \sqrt{p}\,,}
\end{equation}
of the oracle ranker's advantage. Notably, this result is independent of both the SN rate $\mu$ and the available tile count $M$, as long as these are in the regime where the Gaussian approximation is valid.

\subsubsection{The yield ratio}

We measure the performance of a ranker by computing the ratio, $R$, of a ranker's signal yield to that of the
oracle ranker. For the greedy ranker,
\begin{equation}\label{eq:R}
  R_{\rm greedy} = \frac{E[k_{\rm greedy}]}{E[k_{\rm oracle}]}
    = \frac{p\mu + p\sqrt{\mu}\,a_M}{p\mu + \sqrt{p\mu}\,a_M}\,.
\end{equation}
Dividing numerator and denominator by~$p\mu$ and defining
\begin{equation}\label{eq:y_def}
  y \equiv \frac{a_M}{\sqrt{\mu}} \approx \sqrt{\frac{2\ln M}{\mu}}\,,
\end{equation}
we obtain
\begin{equation}\label{eq:R_y}
  \boxed{R_{\rm greedy} = \frac{1 + y}{1 + y/\sqrt{p}}\,.}
\end{equation}

This yield ratio is between $\sqrt{p}$ (for large $y$) and $1$ (for small $y$). So there is a moderate penalty induced when an imperfect list is used to choose tiles to target. But still, within the Gaussian approximation, even the worst-case scenario is better than the yield ratio $p$ one would \emph{always} obtain with single-object follow-up, demonstrating that a multi-object spectrograph is capable of absorbing a loose candidate selection function.

Meanwhile, the ``random''/passive ranker does not capitalize on the alert stream at all, and its yield ratio is
\begin{equation}
  R_{\rm rand}
  = \frac{1}{1 + a_M/\sqrt{p\mu}}\,,
\end{equation}
vanishing with a growing number of tiles to choose from ($M \to \infty$), or when a very small number of tiles is populated with SN candidates ($\mu \to 0$).

\subsection{Exact Poisson statistics}\label{sec:exact}

\begin{figure}
    \centering
    \includegraphics[width=\columnwidth]{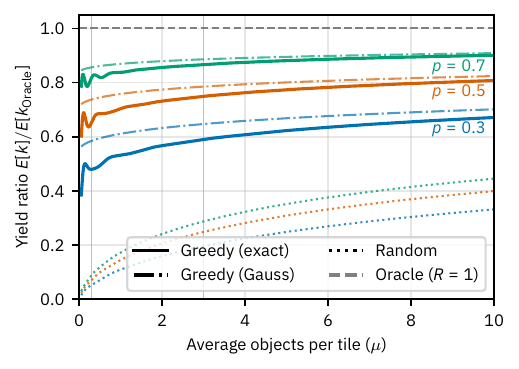}
    \caption{Yield of the top selected tile relative to the oracle ranker, $R = E[k]/E[k_{\rm oracle}]$, as a function of the mean number of candidates per tile~$\mu$, for $M = 300$ tiles and desired-object fractions $p = 0.3$, $0.5$, and $0.7$. Solid lines show the exact Poisson result for the greedy ranker, dash-dotted lines its Gaussian approximation (Eq.~\eqref{eq:R_y}), and dotted lines the random ranker. The dashed line marks the oracle ranker ($R = 1$). The vertical lines at $\mu = 0.3$ and $\mu = 3$ mark the two scenarios used throughout this section, which correspond roughly to volume-limit redshifts of $z \approx 0.15$ and $z \approx 0.3$ for an \SI{8}{deg^2} tile (\Cref{fig:sn_count}). The greedy ranker retains far more of the oracle ranker’s yield than single-object follow-up across the whole range, while the random ranker falls far behind it for small~$\mu$.}
    \label{fig:eff_vs_mu}
\end{figure}

In \Cref{fig:eff_vs_mu}, we plot the yield ratio as a function of the average number of objects (candidates) per tile, $\mu$, computed exactly from Poisson statistics. We derive the Poisson formulae in Appendix~\ref{app:exact_poisson}.

\begin{figure}
    \centering
    \includegraphics[width=\columnwidth]{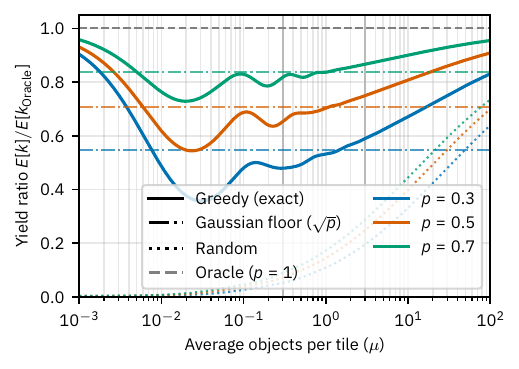}
    \caption{Same as \Cref{fig:eff_vs_mu}, but over the candidate density range of $10^{-3} \le \mu \le 10^2$, on a logarithmic axis. The horizontal lines now mark the Gaussian floor $R = \sqrt{p}$. The exact greedy ranker yield ratio falls below this floor for $\mu \lesssim 1$ and reaches its minimum, a bit above~$p$, at $\mu \approx 0.02$--$0.03$. At even smaller~$\mu$, at most one tile contains a candidate and both rankers select it, so the ratio rises again.}
    \label{fig:eff_vs_mu_log}
\end{figure}

We find that the Gaussian approximation is qualitatively correct but deviates at small~$\mu$, where the Poisson distribution is strongly skewed and discrete.\footnote{The slowly converging first-order expansion used for $a_M$ does not account for this difference. Replacing it with the exact expected maximum of $M$ standard normal draws changes the Gaussian yield ratio by only 0.3--2.4\% for $p = 0.3$--$0.7$ and $\mu = 0.3$--$10$, smaller than its deviation from the exact Poisson result throughout this range.} The log-scale plot (\Cref{fig:eff_vs_mu_log}) extends the range to $10^{-3} \le \mu \le 10^2$ and shows both limits. For large~$\mu$, the Poisson distribution approaches a Gaussian, and the greedy ranker's yield ratio rises towards~1. For very small~$\mu$, the ratio also rises towards~1 again, since for this case at most one tile in the pool has a candidate, and both rankers select it.

In between, the exact yield ratio falls below the Gaussian lower bound $\sqrt{p}$ for $\mu \lesssim 1$ (for $p = 0.7$) to $\mu \lesssim 1.5$ (for $p = 0.3$). It dips most strongly for $\mu$ around 0.01 to 0.1, reaching a minimum a bit above $p$ at $\mu \approx 0.02$--$0.03$.\footnote{When $\mu \ll 1$, but not so small that there is only one tile with candidates, tiles contain either one or zero candidates, and almost never more than one. Thus, the best tile the greedy ranker can find will contain only a single object --- which is a desired object exactly with probability $p$. The oracle ranker, selecting on the signal directly, is always guaranteed to find a tile with a desired object whenever one exists anywhere in the pool. In this worst-case scenario, the greedy ranker yield is thus a fraction~$p$ of the oracle ranker's, recovering $R_{\rm greedy} \to p$. The exact Poisson calculation shows that this case is never reached.}

We should note, however, that this worst case is not relevant in practice. $R_{\rm greedy}$ only comes close to $p$ if the average number of candidates per tile is of order a few hundredths.\footnote{So small, in fact, that this regime lies outside the range of the linear plot in \Cref{fig:eff_vs_mu}.} For an \SI{8}{deg^2} tile, this is the number of candidates out to $z\approx 0.06$, all of which are nearby and bright. They would only require a typical exposure time of less than a minute on 4--\SI{8}{m} class telescopes, so for them a loose selection cut does not hurt anyway.

For any realistic scenario, where the MOS targets higher redshifts with exposures on the order of tens of minutes, the average number of objects per tile is at least of order unity. Here, the yield ratio is close to or above the Gaussian lower limit of $\sqrt{p}$: at $\mu = 1$, it lies within 3\% of $\sqrt{p}$ for $p = 0.3$ and matches it for $p = 0.7$, and it exceeds $\sqrt{p}$ for all $p \geq 0.3$ once $\mu \gtrsim 1.5$. This demonstrates the MOS's ability to absorb loose selection cuts.

Thus, the exact Poisson calculation corroborates the qualitative analysis of the Gaussian approximation. This general result is also consistent with \T, where the assumed fraction of non-Ia contaminants only minimally affects results in direct simulations of the specific DESI~Run~1 scenario. A large fraction of the achievable yield is retained even though desired objects cannot be selected directly.

\subsection{Dependence on the tile pool $M$}

\begin{figure}
    \centering
    \includegraphics[width=\columnwidth]{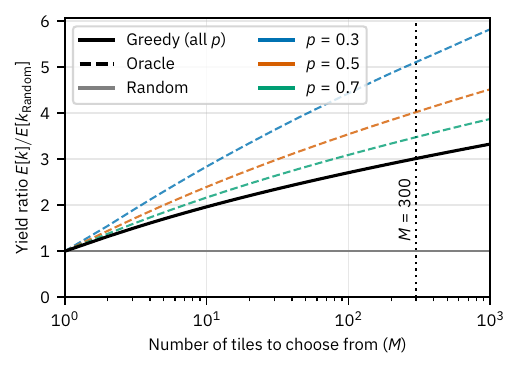}
    \caption{Top-tile yield relative to the random ranker, $E[k]/E[k_{\rm rand}]$, as a function of the number of tiles~$M$ available to select from, computed with exact Poisson statistics for $\mu = 3$ candidates per tile. The solid black line shows the greedy ranker, whose ratio relative to the random ranker does not depend on~$p$. The colored dashed lines show the ratio for the oracle ranker for $p = 0.3$, $0.5$, and $0.7$. The gray horizontal line marks the random baseline, and the vertical dotted line the DESI Run~2-like pool of $M = 300$ tiles. The yield relative to random grows more slowly than $\ln M$, so enlarging the tile pool improves the yield further, but only slowly.}
    \label{fig:eff_vs_m}
\end{figure}

The yield of any active trigger relative to passive/random triggering grows with the number of tiles one can select from. In the Gaussian approximation, the greedy ranker's yield relative to random is $1+a_M/\sqrt{\mu}$, so it grows more slowly than logarithmically. Doubling the number of tiles multiplies $a_M$ by $\sqrt{1 + \ln 2 / \ln M}$, an increase of only $\approx6\%$ for $M = 300$, and less for larger~$M$.

\Cref{fig:eff_vs_m} illustrates how slowly the yield relative to the random ranker grows with the number of tiles~$M$ to choose from. A larger footprint overlap with Rubin increases~$M$, but it does not change the mean number of candidates per tile,~$\mu$, which is set by the tile area and the surface density of live supernovae. To give $M$ a concrete value, we use a worked example modelled on DESI Run~2 (marked vertical line), in which DESI overlaps with Rubin's Wide Fast Deep survey by $\sim\SI{5000}{deg^2}$, i.e.\ $\sim600$ tiles of \SI{8}{deg^2} each. We approximate that on average about half of them are observable on a given night, so that $M \approx 300$. Because DESI, unlike Rubin, is in the Northern Hemisphere, increasing the footprint overlap dramatically is unrealistic. However, the plot shows that this does not meaningfully impede DESI's ability to produce a large SN sample from Rubin transient alerts: even three times the overlap would improve the yield of the top tile by only $10\%$ for $\mu = 3$. \Cref{fig:eff_vs_m} shows only the best tile of a single night; a survey that observes many tiles every night depends more strongly on~$M$. Losing tiles costs more than adding the same number gains, however, and if many tiles are observed per night, reducing the overlap to a third would lower the yield by up to $30\%$. The existing overlap should therefore be used as fully as possible.

Most of the increase in yield relative to the random ranker is already realized by a modest pool: going from $M = 1$, where there is no choice and the greedy ranker reduces to random, to $M = 300$ raises the yield of the top tile by about a factor of three for $\mu = 3$, while further enlarging the pool adds little. This example illustrates that, at realistic pool sizes, the selection efficiency is mainly limited by the Poisson fluctuations of individual tiles, not by the breadth of the pool to choose from. Once the total number of observed SNe is limited by the follow-up capacity rather than by the number of available candidates, it is easier to increase this number by optimizing observing strategies than by extending a survey footprint.

The one exception is again the lowest-redshift regime, where follow-up is limited by the SN~Ia rate. With typically no multiplexing possible, and exposure times short relative to the observing overheads, the number of low-$z$ targets one can follow up is then directly proportional to the footprint. In this regime, a multi-object spectrograph has no advantage over a single-object spectrograph, since both observe one candidate per pointing, and the total number of SNe~Ia observed is set by how much of the Rubin footprint a program can reach. A southern-hemisphere program with a larger overlap with Rubin, such as 4MOST if it used active triggering, would therefore follow up more of these low-redshift supernovae than DESI.

\begin{figure}
    \centering
    \includegraphics[width=\columnwidth]{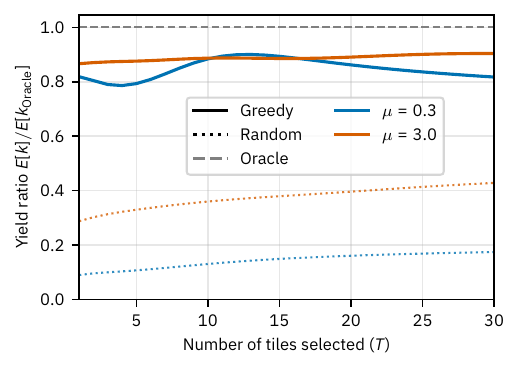}
    \caption{Yield of the top~$T$ selected tiles relative to the oracle ranker's top~$T$ tiles, as a function of the number of selected tiles~$T$, for $M = 300$, $p = 0.7$, and $\mu = 0.3$ and $3$ (colors). Solid lines show the greedy ranker and dotted lines the random ranker; the dashed line marks the oracle. For $\mu = 3$, the gap between greedy and oracle narrows overall with~$T$. For $\mu = 0.3$, the greedy ranker catches up with the oracle up to $T \approx 15$ and falls behind again for larger~$T$, but still collects almost five times as much as the random ranker at $T = 30$.}
    \label{fig:eff_vs_t}
\end{figure}
\subsection{Selecting the top $T$ tiles}\label{sec:topT}

So far, we compared the selection advantages when only the top-ranking tile with the most candidates is selected. In practice, a survey observes more than one tile per night. \Cref{fig:eff_vs_t} plots the yield ratio comparisons as a function of how many top tiles $T$ are selected. For the higher-exposure scenario with a larger redshift reach, amounting to $\mu = 3$ candidates per exposure (all candidates, of which a fraction~$p$ are desired; see \Cref{fig:sn_count}), the gap between the realistic greedy ranker and the oracle ranker shrinks slightly overall as more tiles are selected, from 13\% for the top tile to 10\% for the top 30 tiles, since both rankers are increasingly forced to dip into typical tiles.

For $\mu = 0.3$, which corresponds to a shallow tier, the yield ratio instead varies between about 0.8 and 0.9, because the counts are small integers. Beyond the first fifteen or so tiles, the greedy ranker almost only finds tiles with a single candidate, which is a desired object with probability~$p$. This does not mean one should stop selecting tiles --- even when actively selecting the top 30 tiles, the yield is still almost five times that of random passive-trigger selection.

As expected, the greedy ranker also outperforms the oracle ranker in terms of total objects acquired. With single-object follow-up, loose selection criteria (low~$p$) shrink the SN~Ia sample in proportion to~$p$ at a fixed total number of objects. Multiplexing can absorb much of this loss in the SN~Ia sample while also growing the total sample.

\subsection{Where active triggers help most}\label{sec:where}

\begin{figure*}
  \centering
  \includegraphics[width=\textwidth]{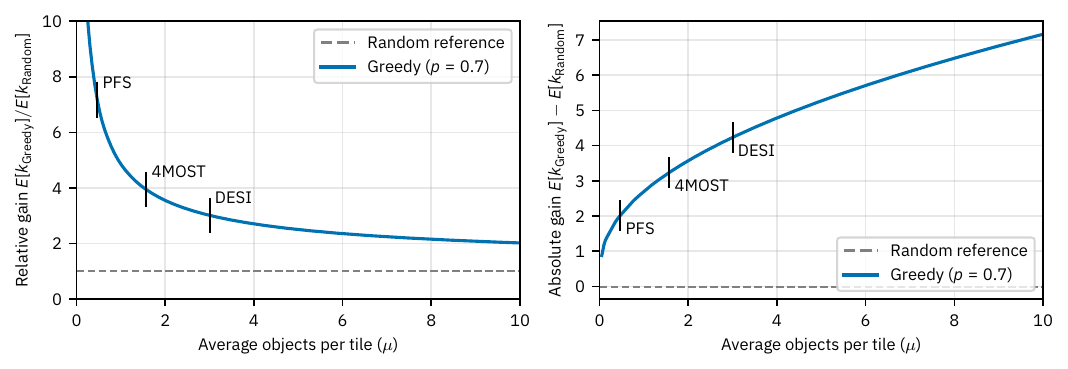} 
  \caption{Gain of the greedy ranker over random, alert-agnostic tile selection for the top tile, as a function of the mean number of candidates per tile~$\mu$, for $M = 300$ and $p = 0.7$ (all SNe~Ia desired). Left: relative gain $E[k_{\rm greedy}]/E[k_{\rm rand}]$. Right: absolute gain $E[k_{\rm greedy}] - E[k_{\rm rand}]$ in desired objects. The dashed lines mark the random baseline. The relative gain is largest at small~$\mu$, i.e.\ for a shallow low-redshift tier or an instrument with a small field of view, where it reaches a factor of nine at $\mu = 0.3$. The absolute gain is largest at large~$\mu$, i.e.\ for deeper exposures or larger fields of view. Vertical marks show~$\mu$ for single pointings of Subaru/PFS (\SI{1.25}{deg^2}), 4MOST (\SI{4.2}{deg^2}), and DESI (\SI{8}{deg^2}) at a common redshift reach of $z_{\rm VL} \approx 0.3$. These values count all candidates near peak ($\pm\SI{5}{d}$), including contaminants; about $30\%$ of them are volume-limited SNe~Ia (\Cref{fig:sn_count}). Active triggering therefore helps in all scenarios.}
  \label{fig:greedy_vs_random}
\end{figure*}

The ``greedy vs oracle'' ranker study showed that a multi-object spectrograph absorbs the cost of loose cuts. The ``greedy vs random'' ranker comparison (\Cref{fig:greedy_vs_random}) shows that the largest relative benefits are to be found where the mean number of live transients per tile is lower. This is the case for a deliberately shallow tier (e.g.\ the shorter bright-time exposures that DESI takes when conditions are poorer), for an instrument with a smaller FoV, or both. Random triggering wastes the most in these scenarios, because when desired objects are scarce, a randomly selected pointing is often empty, whereas an active trigger reliably finds the few tiles that are populated. In terms of a multi-tiered survey, boosting the low-redshift follow-up capabilities adds SNe where they are otherwise scarce, and thus extends the redshift range over which a sample coming from the same photometry has significant statistical weight. One could thus potentially forego the need for an external low-$z$ anchor, as alluded to in \T, which would otherwise have to be cross-calibrated and thus be more vulnerable to systematics \citep[e.g.][]{Efstathiou2025}.

For cases where a single exposure reaches many objects at once, while the relative gap between active and random tile selection closes, the absolute gain in the number of observed supernovae is still growing. The large~$\mu$ is what delivers a high total object count despite the smaller relative Poisson fluctuations.

For the instruments marked in \Cref{fig:greedy_vs_random}, active triggering yields about $6$ instead of $2$ desired objects per pointing for DESI and $4$ instead of $1$ for 4MOST, counting all SNe~Ia as desired ($p = 0.7$), i.e.\ three and four times as many. For PFS, a randomly chosen pointing contains on average only a third of a desired object, while the richest of 300 tiles contains two, i.e.\ seven times as many. The gain in absolute numbers runs the other way, from $4$ additional objects per pointing for DESI to $2$ for PFS. The instrument with the smallest field of view thus benefits most in relative terms, and the ones with the largest fields of view gain the most supernovae. These numbers assume the same pool of $M = 300$ tiles, the same redshift reach, and the same freedom to reorder pointings for all three instruments, so they illustrate the scaling with field of view, and should not be understood as a rigorous forecast for each instrument. A smaller pool lowers the relative gain only slowly, e.g.\ for PFS to a factor of five at $M = 30$.

These results provide two complementary justifications for active triggering in survey design. First, active triggering boosts the number of transients observed by a factor of a few across many of the considered scenarios. Second, because the yield ratio is robust to the signal fraction~$p$, loose, reproducible selection cuts can be used without significant loss. With at least about one candidate per tile, this loss is reduced further by selecting multiple top-ranking tiles per night, matching the strategy in \T.

\section{Comparison of Dynamic Scheduling Strategies}\label{sec:scheduling}

In \S\ref{sec:p}, we ranked the tiles of a single night. A scheduler for a full survey must also decide when to observe each tile: candidates arrive over time and, in our model, expire after a fixed observable window, e.g.\ because they have faded to the point where their spectra would be too noisy, and the number of tiles that can be observed changes from night to night. In this section we compare strategies for making these decisions, the simplest of which applies the greedy ranker every night. A realistic tile scheduler may re-weight tiles based on observability, so that a very rich tile at high airmass might be downweighted. But to isolate the differences between strategies, we assign equal cost to all tiles.

Letting tiles accumulate candidates before observing them, which seems intuitively sensible, reduces the yield, which in this section means the total number of candidates observed over the survey. The \strat{greedy} scheduler used in \T, which observes every night the tiles with the most live candidates, performs better, and taking into account the remaining lifetimes of the candidates improves it by several percent. We set up a simplified survey in \S\ref{sec:sched_setup}, define the strategies in \S\ref{sec:strategies}, compare the total numbers of candidates they observe in simulations in \S\ref{sec:sched_results}, and discuss the differences and give a recommendation in \S\ref{sec:sched_discussion}. 

We take the desired-object fraction $p$ as fixed throughout this section, so that the number of desired objects observed is simply the yield times~$p$. The comparison explored here is between follow-up strategies applied to the same pool of candidates. Different cuts at the selection stage would change $\mu$ and $p$, whose effect on the number of desired objects per tile we quantified in \S\ref{sec:p}, but not the ordering of the strategies (\S\ref{sec:sched_discussion}), so we do not return to them.

\subsection{Setup and assumptions}\label{sec:sched_setup}

We consider a main survey with $M$ available tiles, as earlier, off which the SN~Ia survey is piggybacked. We assume that candidate arrivals on different tiles are uncorrelated: they appear on each tile independently, drawn from a Poisson distribution with rate $r$ per night, and remain observable for $\tau$ nights before expiring. A candidate arrives on the night of its trigger, i.e.\ the first alert that passes the selection cuts, and its observable window of $\tau$ nights is counted from that night, as for the fixed trigger-relative window of \S\ref{sec:practical}. An unobserved tile contains, in steady state, an average of $\mu = r\tau$ live candidates, with remaining lifetimes distributed uniformly over $\{1,\dots,\tau\}$. Observing a tile captures all of its live candidates. We denote by $n_i(s)$ the number of current candidates of tile $i$ that are still alive $s$ nights from now, so that $n_i(0)$ is the current count of the tile.

The follow-up capacity, $C_t$, i.e.\ the number of tiles that can be observed on night $t$, follows the synodic period of the moon. The moon-free fraction of the night is approximated by $f(d) = |1 - 2d/29|$, where $d$ is the number of days since new moon, so that $f = 1$ at new moon ($d = 0$) and $f = 0$ at full moon ($d = 14.5$). We assume, rather pessimistically, and to exemplify the difference between schedulers knowing and not knowing future capacities, that observations can only occur when the moon is not up.

In this scenario, the nightly capacity is $C_t = 2Cf(d)$, rounded to the nearest integer. Since $f$ averages to $1/2$ over a lunar cycle, $C$ is the mean nightly capacity, and $2C$ is the capacity of a fully dark night. For $C = 5$,\footnote{We simulate a single tier. For comparison, DESI was designed to observe 9929 dark and 5676 bright tiles in five years \citep{Schlafly2023}, i.e.\ about 5 dark and 3 bright tiles per night when averaged over the whole year, including downtime. The number on a good night is much higher, while only about a third of the footprint overlaps with Rubin's Wide Fast Deep survey.} the capacity decreases from 10 pointings at new moon to zero on the two nights around full moon. To simplify the comparisons, we do not model weather. We also take the alert rate $r$ to be the same for all tiles and constant in time, i.e.\ we do not model the cadence of the imaging survey that produces the alerts, gaps in its coverage, or variations in its depth over the footprint. Within one candidate lifetime, only a small fraction of the tiles is observed (about 50 of 300 in the simulations of \S\ref{sec:sched_results}). At any given time, most tiles have therefore not been observed recently (relative to one candidate lifetime), hence they contain close to their steady-state average of $\mu$ live candidates.

\subsection{Strategies}\label{sec:strategies}

We compare three realizable scheduling strategies, each described in one of the following subsections and listed in \Cref{tab:scheduling}: \strat{batch} (\S\ref{sec:strat_batch}), \strat{greedy} and its variant \strat{greedy+expiry} (\S\ref{sec:strat_greedy}), and \strat{planner} and its variant \strat{planner+forecast} (\S\ref{sec:strat_planner}). Two reference strategies, \strat{random} and \strat{oracle}, bracket their yields (\S\ref{sec:strat_reference}). In all strategies, ties between tiles that the strategy does not distinguish are broken at random.

\subsubsection{Reference strategies}\label{sec:strat_reference}

The \strat{random} scheduler observes $C_t$ tiles chosen at random each night, ignoring the alerts. The \strat{oracle} scheduler has perfect foresight. Despite the shared name, it differs from the oracle ranker of \S\ref{sec:p}, which knows which candidates are desired, but not the future. Every night, it plans the observations of the next $\tau$ nights, i.e.\ one candidate lifetime, knowing all arrivals and capacities in that period, observes each tile at most once within this plan, and executes the observations planned for the current night. The \strat{oracle} scheduler cannot be implemented in practice and serves as a reference for the yield attainable with perfect knowledge of the arrivals and capacities of the next $\tau$ nights.

\subsubsection{Batch scheduling}\label{sec:strat_batch}

It seems intuitively sensible to let tiles ripen, i.e.\ to leave a tile unobserved for some time so that it accumulates more candidates, since a tile observed too early uses a pointing that would have returned more candidates later. The \strat{batch} scheduler implements this idea, and was the strategy initially explored when preparing \T. The observable area is divided into $B$ batches, and each batch is observed on a fixed periodic schedule, with different batches scheduled on different nights. With $B = \tau$, each batch accumulates candidates for $\tau$ nights between observations. On its scheduled night, the richest $C_t$ tiles of the batch are observed, and the remaining candidates of the batch expire before the batch is scheduled again.

\subsubsection{Greedy scheduler}\label{sec:strat_greedy}

Every night, the \strat{greedy} scheduler observes the $C_t$ tiles with the highest current count $n_i(0)$ among all tiles. This is the strategy simulated in \T. It uses only the count of each tile and ignores when its candidates expire.

We also consider the \strat{greedy+expiry} scheduler, which adds an expiration-based tie-break to the \strat{greedy} scheduler. Tiles are ranked by their current count as in \strat{greedy}, but among tiles tied in count at the selection cutoff, the tile with the smallest $n_i(1)$ is preferred, i.e., the tile that would lose the most candidates if deferred by one night. If tiles are still tied, we compare $n_i(2)$, $n_i(3)$, and so on. Because counts are integers and $\mu$ is small, ties at the cutoff are common, and the tie-break comes into play often. This strategy requires knowledge of the remaining lifetimes of the candidates, but no knowledge of the capacity of future nights, e.g. determined by weather forecasts and the moon.

A related rule is the \strat{threshold} scheduler, which observes a tile only if its count exceeds some $N_{\mathrm{thresh}}$, on the grounds that tiles with few candidates are not worth using up a pointing. When more tiles exceed the threshold than can be observed, the \strat{threshold} scheduler selects the same tiles as the \strat{greedy} scheduler. On nights when fewer than $C_t$ tiles exceed the threshold, it leads to unused capacity, whereas the \strat{greedy} scheduler uses that capacity on the next-richest tiles, which still contain live candidates that would otherwise expire. With a low threshold, it rarely happens that fewer than $C_t$ tiles exceed it, so the \strat{threshold} scheduler is nearly equivalent to \strat{greedy}. A threshold high enough to restrict observations to tiles with many candidates, however, frequently leaves pointings unused. Using a sub-threshold pointing cannot lower the expected yield: at worst, it captures candidates that would have been observed on a later night anyway. In this model, a threshold thus cannot do better than spending the sub-threshold pointings on the next-richest tiles, and therefore we do not simulate it. DESI is a special case, because its footprint only partially overlaps with Rubin, so a pointing withheld from a candidate-poor tile \emph{inside} the footprint overlap is not lost, but goes to a tile \emph{outside} the overlap that eventually has to be observed by the main survey anyway (\S\ref{sec:integration_realistic}).

\subsubsection{Lifetime-aware planner}\label{sec:strat_planner}

The \strat{planner} scheduler and its variant \strat{planner+forecast} use the remaining lifetimes of the candidates to plan observations over several nights. The two variants differ only in the capacity assumed for future nights. The \strat{planner} scheduler assumes the mean capacity $\bar{C} = C$ for every future night, and therefore uses, like \strat{greedy+expiry}, only information available on the current night. The \strat{planner+forecast} scheduler uses the true capacity of each future night, as given by the lunar cycle, i.e.\ it assumes a perfect forecast of the follow-up capacity.

Each night, both draw up a tentative schedule for the next $H$ nights, which we call the planning horizon. The schedule assigns each tile to at most one of these nights, or to none, and assigns to each night at most as many tiles as it has pointings. Observing tile $i$ on night $t+s$ gives a score of $n_i(s)$, the number of the tile's current candidates that are still alive on that night. Among all such schedules, they select the one that would observe the largest total number of candidates. A tile whose candidates are about to expire is thus worth observing soon, while a tile whose candidates were recently discovered can be deferred to a later night with little loss. Finding this schedule is an instance of the assignment problem, i.e. the problem of matching items (here tiles) to slots (here pointings on a given night) such that the total value of the matches is maximal. Both variants solve this problem exactly every night.\footnote{In our simulation code, this is implemented as follows: We build a matrix with one row per tile and, for each night $s$ of the horizon, as many identical columns with entries $n_i(s)$ as pointings are assumed for that night, plus one column of zeros per tile for ``not observed''. The maximum-weight assignment of rows to columns, computed with \texttt{scipy.optimize.linear\_sum\_assignment}, gives the plan, of which only the current night is executed. Pointings left empty by ties at zero value are filled with \strat{greedy+expiry}, and a small random offset per tile breaks ties between tiles. The \strat{planner} scheduler uses the true capacity of the current night and five pointings for every later night.}

Future candidate arrivals are unknown and so can't be included in the planning process. Observations planned for the current night are executed, and the problem is solved again the following night with updated candidate lists. With a horizon of one night ($H = 1$), both reduce to \strat{greedy}.

\subsection{Simulation results}\label{sec:sched_results}

We simulate a survey of $M = 300$ tiles with $r = 0.1$ candidates per tile per night and $\tau = 10$ nights ($\mu = 1$ live candidate per tile) over 200 nights, with the nightly capacity following the moon phase as in \S\ref{sec:sched_setup} with an average of $C = 5$ tiles per night. We repeat the simulation for 100 realizations of the candidate arrivals. Each realization starts at new moon and has a burn-in phase of 20 nights, during which the strategies are run but no yield is recorded, so that the candidate pool reaches the steady state under each strategy. Within a realization, all strategies are run on the same arrivals and nightly capacities, so that the differences between strategies are much less affected by the random fluctuations of the arrivals between realizations than the yields themselves. The planners are evaluated for $H = 1,\dots,10$, and batching for $B = \tau$.

\begin{figure}
  \centering
  \includegraphics[width=3.5in]{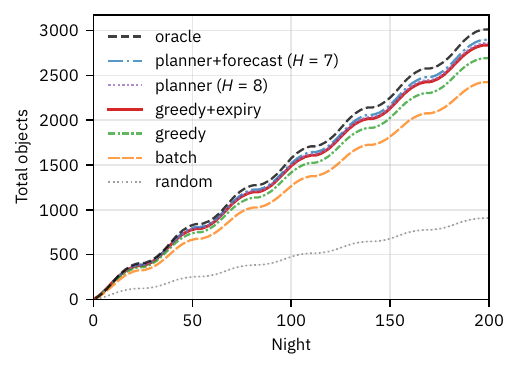}
  \caption{Cumulative number of candidates observed over the simulated survey for all schedulers, with $M = 300$ tiles, $\mu = 1$ candidate per tile, $\tau = 10$ nights, and the lunar capacity cycle with an average of $C = 5$ tiles per night. The planners plan with a horizon of $H = 7$ (with forecast) and $H = 8$ days.}
  \label{fig:scheduling_yield}
\end{figure}

\Cref{tab:scheduling} and \Cref{fig:scheduling_yield} summarize the results. The \strat{greedy} scheduler yields three times as much as the \strat{random} scheduler. This is the advantage of ranking tiles found in \S\ref{sec:p}, now sustained over a full survey. It is smaller than the factor of four expected from \S\ref{sec:p} for the top five tiles of a single night, because observing the richest tiles removes their candidates from the pool. The \strat{greedy} scheduler also yields $11\%$ more than the \strat{batch} scheduler, and the \strat{greedy+expiry} scheduler yields $5\%$ more than the \strat{greedy} scheduler. The \strat{planner} scheduler improves on this by less than $1\%$, and the \strat{planner+forecast} scheduler, which uses the forecast capacity, by $2\%$. Of the gain of the \strat{planner+forecast} scheduler over the \strat{greedy} scheduler, $70\%$ is thus obtained by the expiry tie-break alone, and $80\%$ by the \strat{planner} scheduler, i.e.\ without knowledge of future capacity. The \strat{oracle} scheduler exceeds the \strat{planner+forecast} scheduler by $4\%$, and the \strat{greedy+expiry} and \strat{planner} schedulers both come within $6\%$ of it.

\begin{figure}
  \centering
  \includegraphics[width=3.5in]{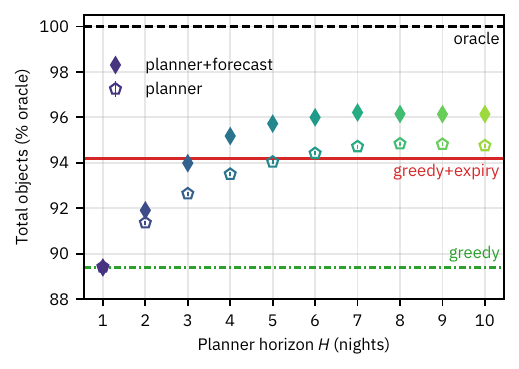}
  \caption{Number of candidates observed by the \strat{planner} (constant capacity) and \strat{planner+forecast} schedulers as a percentage of the number observed by the \strat{oracle} scheduler, as a function of the planning horizon $H$ in nights. For $H = 1$, both reduce to \strat{greedy}.}
  \label{fig:horizon_sweep}
\end{figure}

\Cref{fig:horizon_sweep} shows the yield of both planners as a function of the horizon, $H$ nights. For both variants the yield increases with $H$ and saturates for $H \gtrsim 7$; the differences between $H = 7$ and $H = 10$ are not significant. The two variants coincide at $H = 1$, where both are equivalent to \strat{greedy}, and separate as the horizon grows. The \strat{planner} scheduler reaches the yield of \strat{greedy+expiry} between $H = 5$ and $H = 6$.

\begin{table}
  \centering
  \caption{Total number of candidates observed, $N_{\rm obs}$, by each scheduler over the 200-night simulated survey with moon-phase-dependent capacity (\S\ref{sec:sched_setup}), averaged over 100 realizations of the candidate arrivals, and as a percentage of the number observed by the \strat{oracle} scheduler. The $95\%$ confidence intervals on these means have half-widths of about 6, i.e.\ $0.2\%$ of the \strat{oracle} number, while the number in a single realization scatters by about $1\%$. All schedulers are run on the same arrivals in each realization, so differences between them are determined more precisely than the uncertainty of the individual numbers. The last column gives the section in which each scheduler is defined. The \strat{planner+forecast} scheduler uses $H = 7$, the \strat{planner} scheduler $H = 8$, and the \strat{batch} scheduler $B = \tau$.}
  \label{tab:scheduling}
  \begin{tabular}{lccc}
    \hline
    Scheduler & $N_{\rm obs}$ & \% \strat{oracle} & Section \\
    \hline
    \strat{oracle}                & 3016.1 & 100.0 & \ref{sec:strat_reference} \\
    \strat{planner+forecast}      & 2901.8 &  96.2 & \ref{sec:strat_planner} \\
    \strat{planner}               & 2860.3 &  94.8 & \ref{sec:strat_planner} \\
    \strat{greedy+expiry}         & 2840.8 &  94.2 & \ref{sec:strat_greedy} \\
    \strat{greedy}                & 2696.1 &  89.4 & \ref{sec:strat_greedy} \\
    \strat{batch}                 & 2427.3 &  80.5 & \ref{sec:strat_batch} \\
    \strat{random}                &  908.6 &  30.1 & \ref{sec:strat_reference} \\
    \hline
  \end{tabular}
\end{table}

\subsection{Discussion and recommendation}\label{sec:sched_discussion}

We have repeated the simulations with a constant nightly capacity and with other values of $\mu$ and $C$. The ordering of the strategies does not change, except that the planners can yield slightly more or less than \strat{greedy+expiry}, depending on the scenario.\footnote{We tested $\mu = 0.3$, 1, and 3 for $C = 5$, $C = 1$ and 10 for $\mu = 1$, and $\mu = 3$ with $C = 1$, all with the lunar cycle, and a constant capacity of $C = 5$ for $\mu = 1$. Relative to \strat{greedy+expiry}, \strat{planner+forecast} ranges from nearly equal yield to $5\%$ more, and \strat{planner} from $2\%$ less to $5\%$ more. Both do best for a constant capacity.} 

\subsubsection{Why waiting for tiles to accumulate candidates does not help}

It may seem sensible to leave a tile unobserved so that it accumulates more candidates, but waiting does not make a tile accumulate candidates any faster. Candidate arrivals are Poisson with a rate that depends neither on when a tile was last observed nor on how many candidates it already contains. No strategy therefore changes how many candidates arrive over the survey, and the only quantity a scheduler controls is which of them expire before they are observed. Waiting on a rich tile does not add to its expected future arrivals, but it exposes its current candidates to expiry. Since a tile that has gone unobserved for longer is on average richer (higher $n_i(0)$), the \strat{greedy} and \strat{planner} schedulers already favor such tiles by selecting the richest ones directly. This argument assumes that a tile can be observed any number of times; we examine the case of surveys with a fixed number of visits per tile in \S\ref{sec:integration}.

\subsubsection{Why batching has lower yield}

The \strat{batch} scheduler has a lower yield than the \strat{greedy} scheduler for two reasons. First, it observes the richest $C_t$ tiles within the scheduled batch rather than the richest tiles on the sky. A tile in another batch may contain more candidates on a given night than any tile in the scheduled batch. The \strat{greedy} scheduler observes it that night, while the \strat{batch} scheduler can observe it only on its own batch's date, by which time some of its candidates may have expired. Second, candidates in the scheduled batch that are not among the top $C_t$ tiles expire before the batch is scheduled again. The \strat{greedy} scheduler re-evaluates all tiles every night, so a rich tile that is skipped on one night, e.g.\ because upward fluctuations in the arrivals on other tiles pushed it just below the cut, remains eligible and can be observed a night or two later, as long as it is still among the richest tiles.

\subsubsection{Where the gain over greedy comes from}

For $\mu = 1$, even the highest-ranked tiles contain only a few candidates. At steady state, fewer than ten tiles contain three candidates and hardly any contain more. The lowest-ranked pointings of a night are therefore typically contested by about twenty tiles with the same count. The candidate count does not differentiate between these tiles, but their remaining lifetimes determine how many candidates are lost if a tile is deferred. This is why the expiry tie-break alone gives most of the gain.

The \strat{planner} scheduler additionally compares tiles with different candidate counts and considers deferral over several nights. It may, for example, prefer a tile with two candidates that expire tomorrow over a tile with three recently discovered candidates, since the latter can still be observed a few nights later with little loss. However, this adds little to the yield ($<1\%$) compared to the tie-break approach.

The \strat{planner+forecast} scheduler adds knowledge of how the capacity changes over the lunar cycle (and in practice, with weather). During the period before full moon, the capacity is decreasing, so future pointings are scarcer than the \strat{planner} scheduler assumes, and deferring a tile is more costly. Conversely, after full moon, more pointings are available in the coming nights than on the current one, and deferring is cheaper. Using this information requires a horizon long enough to cover a substantial change in capacity, which is why the difference between the two planners grows with $H$, peaking at $H \approx 4$--$5$ and narrowing slightly beyond (\Cref{fig:horizon_sweep}).

The remaining $4\%$ in yield between the \strat{planner+forecast} scheduler and the \strat{oracle} scheduler is due to knowledge of future arrivals, i.e. of which tiles will fluctuate upward in the coming nights, which is not available to any realizable scheduler.

The size of the gaps between strategies depends on the regime. Knowing the remaining lifetimes of the candidates is most valuable when many tiles are tied or nearly tied at the selection cutoff, i.e. for low $\mu$ and many pointings per night. For $\mu = 3$ and $C = 1$, with the same lunar cycle, we find a gain of \strat{planner+forecast} over \strat{greedy} of only $2\%$. In this (more DESI-like) case, other constraints play a more significant role, which we discuss in \S\ref{sec:integration}.

\subsubsection{Imperfect knowledge of future capacity}

The \strat{planner+forecast} scheduler assumes that the capacity of future nights is known exactly, i.e.\ that the forecasts are perfect. The moon-free fraction of each night can be computed, but weather cannot be predicted reliably beyond a few nights (depending on the site and season). Weather losses reduce the value of planning ahead, since the planners defer tiles to nights that may then be lost. To test this, we repeated the simulations with a random $30\%$ of all nights lost entirely, for 512 realizations and $H = 7$. The \strat{planner+forecast} scheduler then yields $1\%$ more than \strat{greedy+expiry} if the losses are forecast perfectly. Without a weather forecast, its already-small advantage disappears. The \strat{greedy+expiry} scheduler, which does not rely on any forecast, is thus nearly on par with the \strat{planner+forecast} scheduler even under ideal conditions, which makes it a simple and robust option.

\subsubsection{Recommendation}

Compared to the \strat{greedy} scheduler of \T, the lifetime-aware strategies provide an improvement of several percent. The \strat{greedy+expiry} scheduler captures most of the gain. We recommend it as the default strategy, since it requires only information available before each night and is robust to unexpected weather losses. Only when the capacity is known reliably several nights in advance, including weather losses, do we recommend the \strat{planner+forecast} scheduler with $H \approx \tau$, which increases the yield by up to a further $2\%$ in our fiducial simulation. For the DESI Run 1 program, \citet[][in prep.]{Banovetz2027} find that the \strat{planner} scheduler does not increase the number of spectra obtained while delaying the survey finish by a few weeks. Whether the planner is worth its additional complexity should therefore be decided with a simulation of the specific survey. 

\section{Multi-tiered surveys}\label{sec:practical}

Surveys such as DESI observe in tiers of different depths. Their deep tier, reaching faint, higher-redshift candidates, is usually observed when conditions are close to ideal, and their shallow tier, reaching brighter, nearer candidates in shorter effective exposures, is observed when conditions are poorer \citep{DESI2016}.

When designing a follow-up program for transients, the different tiers can be used to approximately match exposure times to candidate brightnesses, optimizing the use of available telescope time. However, one must be careful if the goal is a ``wedding-cake''-like structure,\footnote{In imaging surveys, a ``wedding-cake'' design stacks tiers of increasing depth over decreasing areas.} in which each layer corresponds to a tier of a different depth, and each tier yields a volume-limited sample, complete out to a tier-specific redshift, on which a clean cosmological cut can be made.\footnote{We should note that in supernova cosmology, corrections are typically applied to account for incomplete populations. But this requires some prior assumption on the unseen population and the correction itself introduces correlated systematic uncertainties in the cosmological analysis.} The difficulty is that the rule used to assign candidates to tiers can itself bias those volume-limited samples. We show what the assignment rule must satisfy to avoid this: a deeper tier’s selection must not depend on what shallower tiers observed.

\subsection{Splitting tiers by magnitude biases the sample}\label{sec:magsplit}

For the simplest toy model, let's consider two tiers: a deep tier complete to redshift $z_{\mathrm{d}}$, and a shallow tier complete to $z_{\mathrm{s}} < z_{\mathrm{d}}$. The natural first idea is to assign candidates to tiers by apparent magnitude.  Bright objects are allocated to the shallow tier, faint objects to the deep tier, split at some threshold. But apparent magnitude is set jointly by redshift \emph{and} intrinsic luminosity, so a magnitude cut does not cleanly separate redshift ranges. We illustrate how this introduces a bias with the following example:

Consider a supernova just beyond the shallow tier's completeness limit, at redshift $z$ with $z_{\mathrm{s}} < z < z_{\mathrm{d}}$. If it is intrinsically brighter, it can be bright enough to fall on the shallow side of the magnitude split. The shallow tier then observes it --- but the shallow tier's volume-limited sample is cut at $z_{\mathrm{s}}$, so this object, sitting above that cut, is discarded from the analysis. Worse, the deep tier's scheduler now sees the object as already observed and does not count it when ranking its pointings, so it is potentially lost by the deep tier scheduler. Both problems are avoidable, as we show in \S\ref{sec:topdown}. 

The consequence is a selection effect. At redshifts just above $z_{\mathrm{s}}$, intrinsically luminous supernovae are preferentially ``skimmed off'' into the shallow tier and discarded, while fainter supernovae at the same redshift remain available to the deep tier and fully enter its pool. In other words, the object is claimed by a tier that throws it away, and ignored by the tier that could have kept it.

The deep tier's sample near $z_{\mathrm{s}}$ is therefore biased toward intrinsically faint objects, introducing a luminosity-dependent selection that hinders the construction of a volume-limited sample.

\subsection{Top-down scheduling}\label{sec:topdown}

This scheduling bias is removed by a strategy we call ``top-down scheduling''. Label the tiers $T_1,\dots,T_n$ from deepest to shallowest, with $T_k$ reaching depth $d_k$ and complete to redshift $z_k$, so that $d_1 > \dots > d_n$ and $z_1 > \dots > z_n$. We here list the prescription for top-down scheduling:

First, each tier is defined by an \emph{upper} (fainter) magnitude limit only, with no lower (brighter) limit\footnote{A lower limit can be employed to avoid extremely bright objects that would otherwise saturate the spectrograph and pollute the spectra taken by other fibers. But this is a very rare edge case: A rare, extremely bright object would have to coincide with a deep tier tile being picked. In practice, since such a rare and bright object would be highly valuable, one would simply follow it up with a tier shallow enough to avoid saturation.} --- the scheduling of a tier takes into account every candidate brighter than its limit, not just those in a slice of magnitudes.

Second, an observation by tier $T_k$ removes the candidate from the candidate lists of $T_k$ and every shallower tier $T_{k+1},\dots,T_n$, but never from any deeper tier $T_1,\dots,T_{k-1}$. Equivalently, the pool on which $T_k$ optimizes is the set of candidates not yet observed at depth $d_k$ or greater; a candidate already observed by a shallower tier is, as far as $T_k$ is concerned, still pending. Each tier is therefore agnostic to the observations of every shallower tier and informed by those of every deeper one. The deepest tier optimizes as though no other tier existed, and the shallowest tier sees all preceding observations and includes only what remains. This eliminates the previously discussed stealing problem, where shallower tiers claim (and may discard) an object the deeper tier would have otherwise observed. 

As an addendum to the rule, the following may be additionally implemented for efficiency reasons: When tiles of different depths cover the same region, they are scheduled on the same night with the deeper scheduler running first, so that the deep tier extracts what it can before the shallow tier mops up the remainder.

Third, each tier observes its candidates only within a fixed window relative to each transient's trigger, identical for every candidate in the tier, so that, given its trigger, every candidate in a tier has the same number of scheduling opportunities.\footnote{The window is fixed in observer-frame days, since these set the number of scheduling opportunities. In the rest frame it is shorter by a factor $1+z$, e.g.\ $7.7$ instead of $10$ days at $z=0.3$. This dependence on redshift does not introduce a dependence on luminosity at a given redshift.} The trigger is the first alert that passes the program’s cuts.

\subsubsection{Why deeper tiers must be blind to shallower tiers}

It is tempting to drop the second prescription above and rely on the nightly ordering alone --- if the deep scheduler always runs before the shallow one, the shallow tier can only ever claim what the deep tier has declined, and nothing appears to be lost. But this does not entirely remove the bias that top-down scheduling aims to avoid, because shallower tiers can still steal objects from the deeper tiers for the subsequent nights.

An example illustrates this point: Consider again a supernova at $z_{\mathrm{s}} < z < z_{\mathrm{d}}$ that is bright enough for the shallow tier. On the first night, the deep scheduler dismisses this supernova because too few deep candidates are in the tile. The shallow scheduler, running afterwards as prescribed, finds the tile worthwhile and observes it. Several nights later, as further transients are discovered, the same tile becomes competitive for the deep tier; but the object is now flagged as observed and no longer counts towards the tile's deep ranking. The deep tier has lost it, and the shallow tier's volume-limited sample, cut at $z_{\mathrm{s}}$, discards it. The ordering within each night was respected throughout, and the object was still skimmed off exactly as in \S\ref{sec:magsplit}. Thus, a nightly deep-to-shallow scheduling prescription is unable to completely eliminate the luminosity-dependent bias of \S\ref{sec:magsplit}, which would reappear, albeit more weakly. The deep tier’s selection must therefore not depend on what shallower tiers observe. Top-down scheduling enforces this.

\subsubsection{The low cost of duplication}

Having deeper tiers schedule regardless of whether a shallower tier may have picked up some objects can sometimes lead to duplicated observations. So there is a price to removing this bias. But in typical scenarios, this is a negligible impact on efficiency.

First, the candidates reachable by a shallow tier are a small minority of the deep tier's pool, roughly given by the volume ratio $(z_{\rm s}/z_{\rm d})^3$ of the two tiers' limiting redshifts, i.e.\ about an order of magnitude for a factor of two in redshift. The duplicate rate --- the fraction of deep-tier fibers spent on objects already observed by a shallower tier --- is therefore correspondingly small. Second, and for the same reason, keeping a small number of already-observed bright objects in the deep scheduler barely perturbs the ranking of deep tiles, which is dominated by the faint majority.

\subsubsection{Fixed observing window per candidate}

We allow observations only within a fixed time window relative to each transient's trigger. The cleanest choice is a short window, sized pessimistically so that even the faintest object admitted to the volume-limited sample reaches a satisfactory signal-to-noise ratio. Otherwise, intrinsically fainter objects could end up being discarded or incorrectly classified. In the case of \T, a ten-day window was chosen such that even an object \SI{1}{mag} fainter than nominal at the tier's maximum redshift could be classified reliably, and coincides with the window in which a Twins Embedding standardization is possible.

Crucially, this window must be the same for every object so that the scheduler gives every triggered object the same number of opportunities. Intrinsically brighter SNe~Ia also have broader light curves: they tend to trigger at an earlier phase and fade more slowly, so they would, in principle, have sufficient SNR beyond the fixed window. But allowing a brightness-dependent window would again introduce a luminosity-dependent selection, because intrinsically more luminous objects would have more scheduling opportunities on average. With a fixed window, the number of scheduling opportunities does not depend on luminosity. The trigger time still does, through the cadence and depth of the imaging survey; this is a property of the alert stream, not of the scheduler. The quality of the spectra also depends on it, which is why the window must be sized for the faintest and fastest-declining candidates expected in each volume-limited sample.

Because deeper tiers are blind to shallower tiers, the window does not have to be the same for all tiers; there is no ``stealing problem''. For example, a low-$z$ tier could be optimized for a low $p$ penalty (\S\ref{sec:p}), and a higher total candidate count --- a larger window reduces the redshift reach, but at the same time permits more live candidates, and this is a tradeoff that needs to be evaluated for every survey individually.

We should mention that prioritizing by remaining lifetime (as discussed in \S\ref{sec:scheduling}) does not bias the volume-limited sample if the fixed-window prescription is upheld --- a candidate's remaining lifetime then only depends on its trigger date and not on its intrinsic luminosity. This would not hold for a brightness-dependent window.

\subsection{Relaxed selection cuts at the level of fiber assignment}

The fixed window is deliberately pessimistic, constructed so that the faintest admissible object clears the signal-to-noise bar, and thus the tile-level selection does not depend on luminosity within the volume limit. But a typical DESI-like survey will still have spare fibers left that can be put on candidates that do not make the window cut. Additionally, one could also employ a different threshold altogether, admitting --- and thus observing --- more transients that would not otherwise make the cut at the tile selection level. 

It is important to distinguish that at the level of tile selection, an extended window reintroduces a luminosity-dependent selection, but a looser selection cut at the fiber assignment level does not perturb the core sample. This optional extension can be kept or discarded after the fact, provided that the program records, for every night, which candidates were live, which of them passed the tile-level cuts, and which tier and tile each spectrum came from.

A relaxed selection cut at the fiber assignment level has additional advantages on top of more objects being observed. On every visited tile, candidates that failed the tile-level cuts are observed anyway, so a SN~Ia on a visited tile is rarely lost to the cuts. Combined with loose cuts at the alert level, which \S\ref{sec:p} showed to be affordable, the extended sample then measures directly how many SNe~Ia the tile-level cuts would have removed. Since tile selection does not depend on the properties of individual candidates, the number of removed SNe~Ia per visited tile is representative of the whole footprint. (The removed \emph{fraction} is not, because visited tiles are selected for being rich in candidates that pass the cuts.) The only limitation is that it does not test what even this loosely filtered alert stream never detected.

\section{Integration into a parent survey}
\label{sec:integration}

So far, we have assumed that the transient program can freely choose which tiles the parent survey observes on a given night. A parent survey, however, usually operates under certain restrictions. Large-scale structure analyses in particular rely on intermediate data releases with uniform coverage, in which every tile of the footprint has been observed the same number of times, so that depth and target completeness do not vary across the footprint and the selection function of the survey remains simple to model (example: DESI Data Release~2 results, \citet{DESIDR2BAO2025}). Furthermore, an actual tile scheduler will typically depend on more variables than a purely greedy-by-count scheduler.

\subsection{Uniform intermediate data releases}

We first investigate how active triggering performs under a spatial uniformity constraint. To model this, we require that every tile receives exactly $P$ visits, and the transient program only reshuffles the visit order. We quantify how much of the yield of active triggering survives this constraint, as a function of the number of passes $P$ between data releases. Since only the order of the visits changes, the sky is covered uniformly at each data release, and the environmental selection discussed by \citet{Truong2027Env} is reduced further.

\subsubsection{Setup}\label{sec:integration_setup}

We use the same setup as in \S\ref{sec:scheduling}, except fixing the observing capacity to a constant $C = 5$ tiles per night,\footnote{With $M = 300$ tiles, one pass then takes $M/C = 60$ nights. Besides simplicity, a constant capacity avoids an artifact of the lunar cycle. Since a pass lasts 60 nights and the lunar cycle 29, consecutive passes would start at different lunar phases, and the observed fraction per pass would change by a few percent even when the scheduler performs identically.} the same average as in \S\ref{sec:sched_setup}. We consider mean live populations of $\mu = 0.3$, 1, and 3 candidates per unobserved tile.

We call the time needed to observe $M$ tiles a ``pass'', and the $P$ passes between two uniform data releases a ``block''. A pass is thus a time interval in which the number of visits equals the number of tiles, not necessarily one visit to every tile. The first pass of a multi-year block with one pass per year, for example, is its first year.

Within a block of $P = 1,\dots,5$ passes, the constrained scheduler observes each night the $C$ tiles ranked highest by the \strat{greedy+expiry} scheduler (\S\ref{sec:strategies}), but only among the tiles that have received fewer than $P$ visits in the current block. A tile that needs a visit on every remaining night of the block to reach $P$ visits is observed first. Towards the end of the block, the freedom to choose tiles thus diminishes, and every tile has received exactly $P$ visits at the end of the block. We compare this with alert-agnostic scheduling, which observes $C$ randomly chosen tiles each night, and with the unrestricted \strat{greedy+expiry} scheduler (equivalent to $P \to \infty$). Ties are broken as in \S\ref{sec:strat_greedy}. We simulate 1000 realizations, each with a burn-in of 20 nights. To make the comparison as fair as possible, all strategies are run on the same candidate arrival streams, and the reference strategies are evaluated over the same nights as the constrained blocks.

We define the observed fraction of an interval, i.e. a single pass or a full block, as the number of transients observed during the interval divided by the number of transients that arrived during it (in this simulation, all tiles are visible at all times).

\subsubsection{Results}\label{sec:integration_results}

\begin{figure}
    \centering
    \includegraphics[width=\columnwidth]{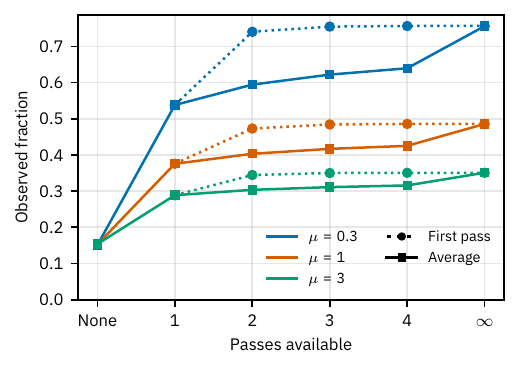}
    \caption{Observed fraction of transients as a function of the number of passes $P$ available between uniform releases, for $M = 300$ tiles, a constant capacity of $C = 5$ tiles per night, and $\mu = 0.3$, 1, and 3 (colors). Dotted lines with circles show the first pass of each block, and solid lines with squares the average over the full block. ``None'' denotes random scheduling, and $\infty$ unrestricted active triggering, for which the first pass and the block average coincide.}
    \label{fig:completeness}
\end{figure}

\begin{figure}
    \centering
    \includegraphics[width=\columnwidth]{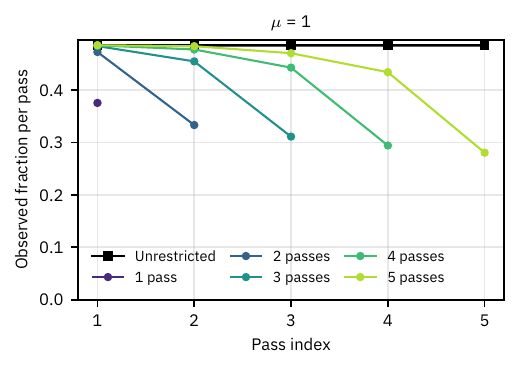}
    \caption{Observed fraction in each pass within a uniform-release block of $P = 1,\dots,5$ passes for $\mu = 1$, compared with unrestricted active triggering. The early passes of each block are nearly as efficient as unrestricted triggering. In the last pass, the scheduler has to visit all remaining tiles regardless of how many candidates they contain, and its observed fraction falls far below the unrestricted value, but is still far above random.}
    \label{fig:completeness-per-pass}
\end{figure}

\Cref{fig:completeness} shows the observed fraction of the first pass of each block and the average over the full block, as a function of the number of passes $P$ between releases. Passive, alert-agnostic scheduling (labeled ``None'' in the figure) observes about 15\% of all transients for every $\mu$. Unrestricted active triggering observes up to five times more at $\mu = 0.3$. With only a single pass per release, every tile has to be visited exactly once, and the observed fraction drops by about 20--30\% relative to unrestricted triggering, while remaining two to three and a half times that of random scheduling. Having two passes per release already raises the observed fraction of the first pass to $>97\%$ of the unrestricted value, and with three or more passes, the first pass is indistinguishable from unrestricted triggering. The first pass here is the first time interval of the block, as defined in \S\ref{sec:integration_setup}, and not a uniform pass over the footprint.

The average over the full block stays well below the unrestricted value. With two passes, the full release cycle retains $\gtrsim80\%$ of the unrestricted yield. Additional passes (beyond two) improve this only slowly.

\Cref{fig:completeness-per-pass} illustrates why this is the case. For $\mu = 1$, all but the last pass of a block have nearly the same yield as unrestricted triggering, while the last pass yields much less. At the start of a uniform block, the scheduler experiences little restriction and behaves like the unrestricted \strat{greedy+expiry} scheduler, simply spending its visits on the richest tiles. These tiles reach their quota of $P$ visits early and become ineligible for further observation, so the pool from which the scheduler can choose shrinks as the block proceeds. Tiles that happened to contain few candidates are deferred, and in the last pass the scheduler has to visit them regardless of their candidate count, until on the final night there is no freedom of choice at all --- exactly the $C$ remaining tiles must be observed. Thus, the longer the block, the more deferred visits accumulate in its last pass. The observed fraction of the last pass decreases with $P$, and the transient yield of a uniform parent survey release is therefore front-loaded.

\subsubsection{Recommendation}\label{sec:integration_recommendation}

For a parent survey that requires uniform intermediate releases, a cadence of two to three passes per release already recovers most of the benefit of active triggering. With two passes, the first pass is nearly as efficient as under unrestricted triggering, and the full release cycle retains around 80\% or more of the unrestricted yield, still increasing the yield over alert-agnostic passive scheduling by a factor of a few. More passes per release improve the average only slowly, since the last pass of each block remains costly. A release cadence of two to three passes therefore provides a good compromise between transient yield and uniform intermediate data products.

\subsection{Outlook: Realistic survey scheduling in DESI}\label{sec:integration_realistic}

The simulations above isolate the effect of the uniformity constraint. A real scheduler also weighs airmass, slew times, moon separation, and the observing program a tile belongs to, and a transient program cannot simply take over the nightly tile selection. For a survey like DESI, the practical interface is the per-tile priority of the survey scheduler \citep{Schlafly2023}. The follow-up program can raise the priorities of tiles that contain live transients, and the scheduler combines them with its own observability terms. \citet[in prep.]{Banovetz2027} implement active triggering in this form for DESI while leaving the scheduler itself untouched. The baseline is a boost in priority that grows with the number of live candidates on a tile, with ties broken by expiry as in \S\ref{sec:strategies}.

Three additions tailored to DESI turn out to increase the yield beyond the methods we have discussed so far, and here we summarize these only briefly, referring the reader to \citet[in prep.]{Banovetz2027} for a detailed discussion. First, tiles in the region that overlaps with the Rubin Wide Fast Deep footprint and that currently contain no transient are actively deprioritized. This is an optimization based on the uniformity constraint discussed above --- tiles are not replenished, so a visit to an empty overlap tile wastes an opportunity that a later transient could have used. Holding such tiles back, in favor of tiles outside the overlap that have to be observed anyway, keeps them for the transients that will arrive in the future. This is especially important for DESI, where only part of the footprint overlaps with Rubin's Wide Fast Deep footprint. Second, dark-time tiles with only one or two candidates do not receive the full boost. They are preferred over empty tiles in the overlap, but almost never over richer tiles. Third, a coverage factor, which has no counterpart among the strategies of \S\ref{sec:scheduling}, lowers the priority of dark-time tiles with at most three candidates in regions where fewer passes remain than on average over the overlap, so that the overlap footprint is used up evenly and stays available for future use for as long as possible. Together, these additions raise the yield further over the \strat{greedy+expiry} boosting scheme alone.

\subsection{Selection effects and limitations of the model}\label{sec:limitations}

Ranking tiles by their candidate counts favors supernovae that share their tile with other candidates. These lie in slightly denser regions, with more massive and more often passive hosts. Two factors keep the resulting distance bias small.

First, the selection couples only weakly to the density field. For the tile sizes and depths considered here, Poisson noise, rather than large-scale structure, dominates the tile-to-tile variance of the counts. At higher redshifts, relative Poisson fluctuations are smaller, but density fluctuations projected along the deeper line of sight are also smaller.

Second, a denser environment biases distances only through effects that the standardization does not remove. For example, this could be a dependence of luminosity on environment beyond the standard host mass step corrections applied \citep{Kelly2010, Sullivan2010, Childress2013}, such as on local star formation at fixed host mass \citep{Rigault2013, Rigault2020}, or lensing \citep{Holz2005} and peculiar velocities \citep{Hui2006, Feindt2013} along the selected sightlines. 

The bias is thus a product of two small factors. It is small compared to current systematic uncertainties, but may become relevant as these shrink, and it can be removed by recording the companion count of every candidate (\citealt{Truong2027Env}, in prep.).

We have otherwise kept the model deliberately simple, so that the results depend only on a few parameters, such as $\mu$, $p$, $M$, and $\tau$, and apply to any MOS and alert stream. Tiles are statistically identical and independent, every candidate on an observed tile is classified, and candidates are observable from the night of their trigger. A specific program can build on these results by adding its own footprint, imaging cadence, contaminants, and alert stream, as \citet[in prep.]{Banovetz2027} do for DESI. Combined with realistic light curves, such simulations also yield the distribution of phases at which the candidates are observed and the spectroscopic success rate, which complete the selection function of the program.

\section{Conclusions}
\label{sec:conclusions}

We explored how active, alert-driven triggering of multi-object spectrographs can obtain large Type Ia supernova samples whose selection is simple to characterize. We summarize the prescriptions here:

Select every night among the observable tiles the ones with the largest number of live candidates. If tiles have equal candidate counts, prefer ones that would lose the most candidates if deferred (\strat{greedy+expiry}, \S\ref{sec:scheduling}). If good forecasts of future observing capacities are available, consider a planner that solves an assignment problem every day, matching tiles to available pointings over multiple nights such that the total count is maximal (\strat{planner+forecast}, \S\ref{sec:strat_planner}). Only implement such a planner if explicit simulations of the survey with a realistic scheduler and realistic weather patterns show it performs better. For a parent survey that requires uniform intermediate data releases, a cadence of two to three passes per release preserves enough freedom in reordering tiles to keep $\gtrsim80\%$ of the yield attainable without this constraint, and requires no additional pointings (\S\ref{sec:integration}). These prescriptions apply to any multi-object spectrograph that can choose the order of its pointings, such as DESI, 4MOST, and Subaru/PFS, and the {\it relative} gain is largest for the instruments with the smallest fields of view (\S\ref{sec:where}).

We addressed potential selection effects in the sample from two sources. First, the cuts that define the alert stream can be loose and reproducible, because a multi-object spectrograph pays a small price for contaminants at such low candidate densities: a tile contains far fewer transients than there are fibers available (\S\ref{sec:p}). Second, tile selection adds no significant selection effects of its own on top of the alert stream.
Ranking tiles by their candidate counts only re-prioritizes the parent survey's queue, so the whole footprint is still observed; the residual preference for supernovae in candidate-rich regions is a second-order effect, small compared to current systematic uncertainties (\S\ref{sec:limitations}; \citealt{Truong2027Env}, in prep.). To keep it that way in multi-tiered surveys, deeper tiers must be blind to what shallower tiers observe, and each tier must use one fixed time window relative to the trigger date for all of its candidates; the number of scheduling opportunities is then independent of luminosity (\S\ref{sec:practical}). With this construction, the scheduler only determines which tiles are observed and when, not which supernovae. The spectroscopic sample thus inherits the selection function of the alert stream, apart from the phase at which each supernova is observed within its window and the spectroscopic success rate, which have to be modeled as for any spectroscopic program (\S\ref{sec:limitations}). For a survey such as DESI, which scales its exposures to a fixed effective exposure time, the latter is a small correction: \T\ show that a single dark-time exposure suffices to classify 99.9\% of the SNe~Ia out to $z_{\rm VL}=0.3$, so essentially the entire volume-limited sample passes.

In a companion paper \citep[][in prep.]{Banovetz2027}, we apply the prescriptions found in this paper to full simulations of the remaining DESI main survey with its tile scheduler and a simulated Rubin alert stream. There, the survey obtains more than three times as many classified transient spectra as the passive baseline, comparable to the prediction in \S\ref{sec:where}. As a bonus, it finishes early. Obtaining over 3000 volume-limited SNe~Ia with spectroscopic classification and redshifts at $z<0.3$ over the remainder of DESI Run~1, this program would distinguish dynamical dark energy from a cosmological constant at more than $5\sigma$ significance if new data confirm the current best-fit values \T.

\begin{acknowledgments}
This work was supported in part by the Director, Office of Science, Office of High Energy Physics of the US Department of Energy under contract No. DE-AC02-05CH11231.

JT acknowledges LLM usage to generate code for simulations and plots (mostly Claude Opus/Sonnet 4.x), and for copy-editing as well as smaller text suggestions (Claude Opus 5.5/5.6). As a check of reproducibility, two AI models (Claude Opus 5.6 and GPT-6.3 Astra) independently re-implemented the calculations and simulations from the text of this paper alone, and recovered its results. The scientific concepts and ideas in this work are those of the authors, as are the mathematical derivations, except for the standard results taken from the cited references. The authors take full responsibility for the content.
\end{acknowledgments}

\begin{contribution}

JT: Conceptualization, Methodology, Formal Analysis, Investigation, Writing --- Original Draft.
GA/SP: Supervision, Writing --- Review \& Editing.
JB: Writing --- Review \& Editing.

\end{contribution}

\software{astropy \citep{astropy:2013, astropy:2018, astropy:2022}, numpy \citep{numpy}, matplotlib \citep{matplotlib}, scipy \citep{scipy}
          }

\bibliography{bib}{}
\bibliographystyle{aasjournalv7}

\appendix

\section{Exact Poisson top-tile yields}\label{app:exact_poisson}

The Gaussian approximation of \S\ref{sec:gaussian} is helpful to build intuition, but breaks down at small~$\mu$, where the Poisson distribution is skewed and discrete. Our subsequent analyses therefore use the exact Poisson expectation values, which we write down here. Let $F_\lambda(k) = \sum_{j=0}^{k} P(j;\lambda)$ be the Poisson CDF, the probability that a tile with mean~$\lambda$ contains at most $k$ objects.

First, the expectation value of a non-negative integer random variable $X$ is the sum of its tail probabilities $P(X > k)$ \citep[e.g.][Ch.~XI]{Feller1968},
\begin{equation}\label{eq:tail_sum}
  E[X] = \sum_{k\geq0} P(X > k) = \sum_{k\geq0}\bigl[1 - P(X \le k)\bigr]\,.
\end{equation}
Second, the maximum of $M$ independent draws is at most $k$ only if every draw is, so its CDF is $F(k)^M$ \citep[e.g.][Ch.~3]{Arnold2008}. Third, given that a tile contains $N$ candidates, the number of desired objects among them is $E[k \mid N] = pN$.

The oracle would select the tile with the largest number of desired objects $k_i$ directly, the maximum of $M$ independent $\mathrm{Poisson}(p\mu)$ draws. Inserting its CDF $F_{p\mu}(k)^M$ into \Cref{eq:tail_sum} gives
\begin{equation}\label{eq:k_oracle_exact}
  E[k_{\rm oracle}] = \sum_{k\geq0}\bigl[1 - F_{p\mu}(k)^M\bigr]\,.
\end{equation}
The greedy ranker selects the tile with the largest total count $N_i$, the maximum of $M$ independent $\mathrm{Poisson}(\mu)$ draws, with CDF $F_\mu(N)^M$. On that tile it collects $pN$ desired objects on average, so that, by \Cref{eq:tail_sum},
\begin{equation}\label{eq:k_greedy_exact}
  E[k_{\rm greedy}] = p\sum_{N\geq0}\bigl[1 - F_\mu(N)^M\bigr]\,,
\end{equation}
i.e.\ $p$ times the expected maximum total count, as in the Gaussian case (\Cref{eq:k_greedy_gaussian}).

For the top $T$ tiles (\S\ref{sec:topT}), the expected yield is the sum of the expected counts of the $T$ richest tiles. The $j$-th richest of the $M$ tiles, with count $X_{(j)}$, contains at most $k$ objects if and only if fewer than $j$ of the $M$ independent tiles contain more than $k$, each with probability $1 - F(k)$, so that $P(X_{(j)} \le k)$ is a binomial probability \citep[][Ch.~3]{Arnold2008}. Inserting this CDF into \Cref{eq:tail_sum}, the expected total $X_{{\rm top}\,T}$ of the $T$ richest tiles is
\begin{equation}\label{eq:topT_exact}
  E[X_{{\rm top}\,T}] = \sum_{j=1}^{T}\sum_{k\geq0}\bigl[1 - P(X_{(j)}\leq k)\bigr]\,.
\end{equation}
In summary, the oracle uses $\lambda = p\mu$, the greedy ranker uses $\lambda = \mu$ with an overall prefactor $p$, and the random ranker yields $Tp\mu$, so that
\begin{equation}\label{eq:yield_order}
  E[k_{\rm oracle}] \geq E[k_{\rm greedy}] \geq E[k_{\rm random}] = Tp\mu\,.
\end{equation}

\end{document}